\documentclass[11pt]{article}

\usepackage[margin=1in]{geometry}
\usepackage[T1]{fontenc}
\usepackage[utf8]{inputenc}
\usepackage{lmodern}
\usepackage{microtype}
\usepackage{amsmath,amssymb}
\usepackage{graphicx}
\usepackage{authblk}

\usepackage[american]{babel}
\usepackage{csquotes}
\usepackage[
  backend=biber,
  style=numeric-comp,
  natbib=true,
  sorting=none,
  doi=true,
  url=false,
  isbn=false,
  eprint=true
]{biblatex}

\usepackage[hidelinks]{hyperref}

\usepackage[dvipsnames]{xcolor}
\usepackage{xstring}

\newcommand{\beqa}{\begin{eqnarray}}   %
\newcommand{\eeqa}{\end{eqnarray}}   %
\newcommand{\beal}{\begin{align}}
\newcommand{\enal}{\end{align}}

\newcommand{\bspl}{\begin{split}}
\newcommand{\espl}{\end{split}}
\newcommand{\bsub}{\begin{subequations}}
\newcommand{\esub}{\end{subequations}}
\newcommand{\bmulti}{\begin{multline}}   %
\newcommand{\beqm}{\begin{mathletters}}   %
\newcommand{\eeqm}{\end{mathletters}}   %

\newcommand{\beq}{\begin{equation}}   %

\newcommand{\eeq}{\end{equation}}   %

\title{%
\includegraphics[width=0.75\textwidth]{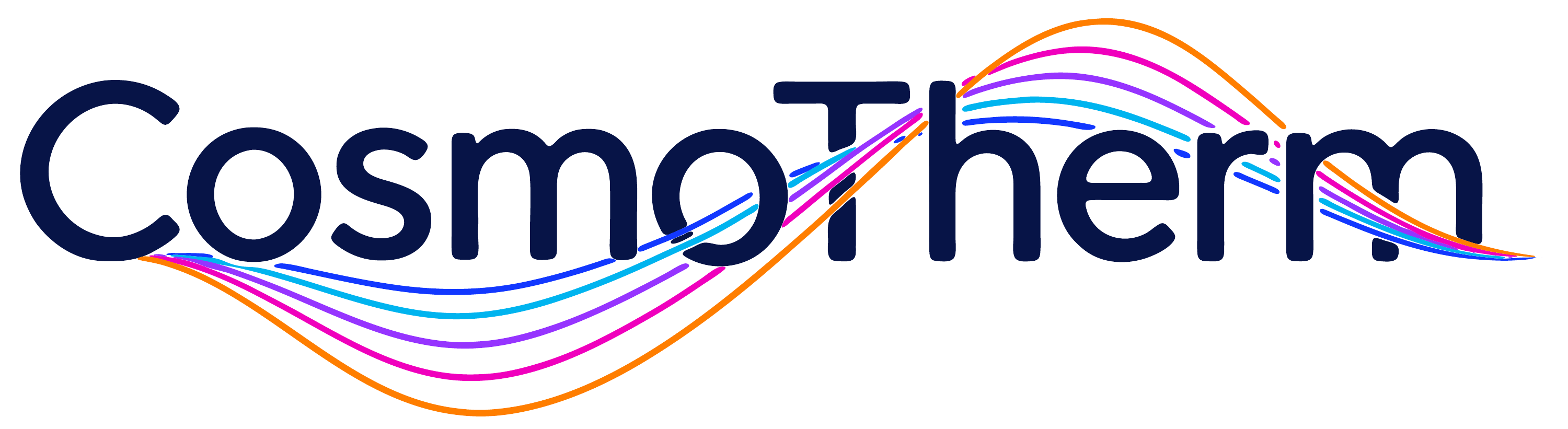}\\[0.5em]
{\tt CosmoTherm}: a numerical framework for cosmological thermalization
and CMB spectral distortions}

\author[a]{Sara Evangelista\thanks{E-mail: \texttt{sara.evangelista@postgrad.manchester.ac.uk}}}
\author[a]{Jens Chluba}
\author[b,$\dagger$]{Sandeep Kumar Acharya}
\author[c,d,$\dagger$]{Boris Bolliet}
\author[e,$\dagger$]{Bryce Cyr}
\author[f,$\dagger$]{Jiten Dhandha}
\author[$\dagger$]{Luke Hart}
\author[g]{Wayne Hu}
\author[$\dagger$]{Thomas Kite}
\author[a]{Andrina Nicola}
\author[h,$\dagger$]{Andrea Ravenni}
\author[i,$\dagger$]{Abir Sarkar}
\author[j]{Rajat M. Thomas}
\author[k]{Geoff Vasil}
\author[g,l]{David Zegeye}

\affil[a]{Jodrell Bank Centre for Astrophysics, School of Physics and Astronomy, The University of Manchester, Oxford Road, Manchester, M13 9PL, U.K.}

\affil[b]{Indian Institute of Astrophysics, 2nd Block, Koramangala, Bangalore 560 034, India}

\affil[c]{Astrophysics Group, Cavendish Laboratory, J.J. Thomson Avenue, Cambridge, CB3 0HE, UK}
\affil[d]{Kavli Institute for Cosmology, University of Cambridge, Madingley Road, Cambridge CB3 0HA, UK}

\affil[e]{Center for Theoretical Physics - A Leinweber Institute, Massachusetts Institute of Technology, Cambridge, MA 02139, USA}

\affil[f]{Kavli Institute for the Physics and Mathematics of the Universe (WPI), UTIAS, The University of Tokyo, Kashiwa, Chiba 277-8583, Japan}

\affil[g]{Kavli Institute for Cosmological Physics, Enrico Fermi Institute, and Department of Astronomy \& Astrophysics, University of Chicago, Chicago IL 60637}

\affil[h]{Barcelona Supercomputing Center, Plaça d'Eusebi Güell, 1-3, 08034 Barcelona, Spain}

\affil[i]{Mahishadal Raj College, Mahishadal, Purba Medinipur, West Bengal - 721628, India}

\affil[j]{AI Center for Precision Medicine, Weill Cornell Medicine - Qatar, Medbay, Doha, Qatar}

\affil[k]{School of Mathematics and the Maxwell Institute for Mathematical Sciences, University of Edinburgh, EH9 3FD, UK}

\affil[l]{Fermi National Accelerator Laboratory, MS209, P.O. Box 500, Batavia, IL, 60510, USA}

\affil[$\dagger$]{Former CMBSPEC team member at JBCA in Manchester, UK}

\date{}
\newcommand{\placeholder}[1]{\textit{#1}}

\begin{document}

\maketitle

\newpage

\section{Summary}
\texttt{CosmoTherm} is a flexible C++ code for modelling the evolution and thermalization of the cosmic microwave background (CMB) photon spectrum throughout cosmic history, originally developed in 2011 \parencite{Chluba2011therm} and then heavily extended as part of the ERC-funded CMBSPEC group activities in Manchester, 2017-2023. It enables the study of CMB spectral distortions (SDs) produced by a wide range of physical processes, e.g., including acoustic heating, decaying, annihilating and interacting particles, cosmic strings and photon conversion processes involving axions or dark photons, forming a rich science case for upcoming CMB spectrometers \parencite[see][for comprehensive overviews]{Chluba2019, Chluba2021, Cyr2026SDscience}.
 
The code evolves the photon Boltzmann equation together with the baryonic plasma, accounting for their mutual interactions mediated by the standard thermalization processes \citep{Zeldovich1969, Sunyaev1970mu, Burigana1991, Hu1993therm}: Compton scattering (CS), double Compton emission (DC) and bremsstrahlung (BR). Cosmological parameters can be varied to explore different cosmological scenarios, and several reionisation models are included using {\tt CosmoRec/Recfast++} \citep{Chluba2010c}, together with the evolution of the global 21cm signal \citep{ADC2022}.
Additional source terms can be readily incorporated \citep{Chluba2013, Chluba2015GII}, allowing the code to be adapted to new research questions. The code can also handle large distortion scenarios \parencite{Chluba2020large, Acharya2022large} and relativistic Comptonization using the exact scattering kernel modelled with {\tt CSpack} \parencite{CSpack2019}. 

In addition to the modelling of the average background distortions, \texttt{CosmoTherm} can also predict their anisotropies. These are treated using the so-called Frequency Hierarchy (FH) approach \parencite{chluba_spectro-spatial_2023-I,chluba_spectro-spatial_2023-II,kite_spectro-spatial_2023-III}, which reduces the complexity of the problem by introducing frequency basis functions, thereby making it possible to compute SD transfer functions and power spectra. \texttt{CosmoTherm} also provides complementary tools for evaluating model predictions against COBE/FIRAS measurements \citep{Fixsen1996, Fixsen2009} through likelihood calculations and for forecasting their detectability with PIXIE-like experiments \citep{Kogut2011PIXIE, Kogut2016SPIE}. The code is available at \url{https://github.com/CMBSPEC/CosmoTherm}.

\section{Statement of need} 

Departures of the CMB energy distribution from a blackbody spectrum encode fundamental information about the thermal history of the Universe and interactions between matter and radiation. They provide a time-dependent probe of pre-recombination physics, complementing CMB temperature anisotropy measurements and offering constraints on both standard cosmological processes and physics beyond the Standard Model \citep{Sunyaev2009,
Chluba2011therm,
Sunyaev2013a, Chluba2013fore, Tashiro2014, deZotti2015, Chluba2016}. The efficiency of thermalization processes decreases as the Universe expands, preventing the blackbody shape from being restored completely and leading to two main distortion signals: the $\mu$-type \citep{Sunyaev1970mu} and $y$-type \citep{Zeldovich1969} distortions, plus some residual ($r$-type) distortions forming during the transition era, which can be modelled using SD signal eigenmodes \citep{Chluba2013PCA}. For a more complete overview of SD physics, we refer the reader to the lecture notes \cite{Chluba2018lecture,
Chluba2025encylopedia}. 

SDs at the level of $\Delta I/I \lesssim 10^{-5}$ remain compatible with COBE/FIRAS data \citep{Fixsen1996, Bianchini2022, Sabyr2025y}, but their small amplitudes pose a significant observational challenge, particularly in the presence of foreground emission \citep{abitbol_pixie}. In recent years, a renewed interest in the field has grown, bringing both new theoretical work and new experimental efforts \parencite[e.g.,][]{Chluba2021}. The balloon-borne spectrometer BISOU \parencite{BISOU}, currently undergoing a Phase A study, serves as a pathfinder for future space-based measurements.  Recently, the space mission FOSSIL \parencite{aghanim2026fossilfuturemissioncmb} has been selected for further study within ESA's M8 programme. At the same time, several ground-based experiments are progressing, such as TMS~\parencite{Jose2020TMS}, ASPERa~\parencite{Mayuri2015}, and COSMO~\parencite{Masi2021}, with TMS targeting measurements at $10-20\,\mathrm{GHz}$. Interpreting these measurements requires numerical tools that connect physical models of energy release and photon injection to the resulting monopole distortions and anisotropies.

In addition, constraints on SD anisotropies can in principle be derived from already existing experiments like \textit{Planck} \parencite{planck_bluebook}, ACT \parencite{Swetz2011}, and the Simons Observatory \parencite{Collaboration2019}, as well as from the planned SKA \parencite{Zegeye2024} and \textit{LiteBIRD} \parencite{LiteBIRD2024}. However, obtaining numerical predictions for SD anisotropies is computationally challenging due to the complexity of the problem. Compared to temperature anisotropies, one has to evolve the perturbations across both wavenumber and frequency, greatly increasing the number of coupled equations to evolve.  To tackle this problem, a series of papers \parencite{chluba_spectro-spatial_2023-I,chluba_spectro-spatial_2023-II,kite_spectro-spatial_2023-III}, followed by subsequent improvements \parencite{Evangelista2025, Chluba2026a,Hu2026gauge}, developed efficient representations that reduce the complexity by at least two orders of magnitude, making its numerical implementation in \texttt{CosmoTherm} feasible. This is known as the FH treatment, and it is based on the fact that every spectral distortion can be approximated as a linear combination of a finite set of spectral shapes. \texttt{CosmoTherm} therefore now allows explicit computation of $\mu-T$ and $y-T$ distortion cross-correlation signals for a number of scenarios.

\section{State of the field}
Early numerical treatments of monopole spectral distortion signals from energy injection go back to the 70's \citep{Illarionov1975b, Illarionov1975}, with refinements developed in the 90's \citep{Burigana1991, Hu1993therm,
Hu1995PhD}. Modern numerical and analytical treatments were developed by \cite{Procopio2009} and \cite{Chluba2005phd}, however, only with {\tt CosmoTherm} did it become possible to treat a wide range of SD scenarios efficiently, including the time-dependence of the problem \citep{Chluba2011therm}.

The SD anisotropy module of \texttt{CosmoTherm} builds on the theoretical foundations \citep{Ma1995, Hu1997} of other Boltzmann codes, specifically CAMB \parencite{CAMB} and CLASS \parencite{CLASSCODE,CLASSII}, which are widely used in cosmology to study CMB temperature and polarisation anisotropies and the matter power spectrum. In their standard temperature-anisotropy treatment, these codes assume a fixed blackbody shape in every direction of the sky, varying only the associated temperature. To study spectral distortions, it is necessary to follow how the distribution across photon energies changes through scattering, emission, absorption and out-of-equilibrium processes, which is the particular focus of \texttt{CosmoTherm}. 


CLASS also has a spectral-distortion module, which uses precomputed Green's functions generated with \texttt{CosmoTherm} \citep{Chluba2013} to provide SD predictions for various heating histories. This provides an efficient treatment of distortions in the linear regime and allows exploring synergies \citep{Lucca2019, Fu2021syn}, but does not include all \texttt{CosmoTherm} functionalities, such as distortion anisotropies or nonlinear spectral evolution or photon injection.
Similarly, the codes \texttt{spectroxide} \parencite{Baker:2026xtc} and \texttt{idistort} \citep{idistort2013} provide possibilities to compute primordial SD signals but for a more limited range of cases. A complementary SD code to compute the cosmological recombination radiation produced by hydrogen and helium around photon decoupling is {\tt CosmoSpec} \citep{Chluba2016CosmoSpec}.
In addition to the modelling of primordial distortions, the late-time contributions from the hot gas in the inter- and intracluster medium \citep{Hill2015} can be computed using {\tt SZpack} with temperature and velocity moments \citep{Chluba2012SZpack, Chluba2012moments}.

\section{Software design}
%


\begin{figure}[t]
    \centering
    \includegraphics[width=1\linewidth]{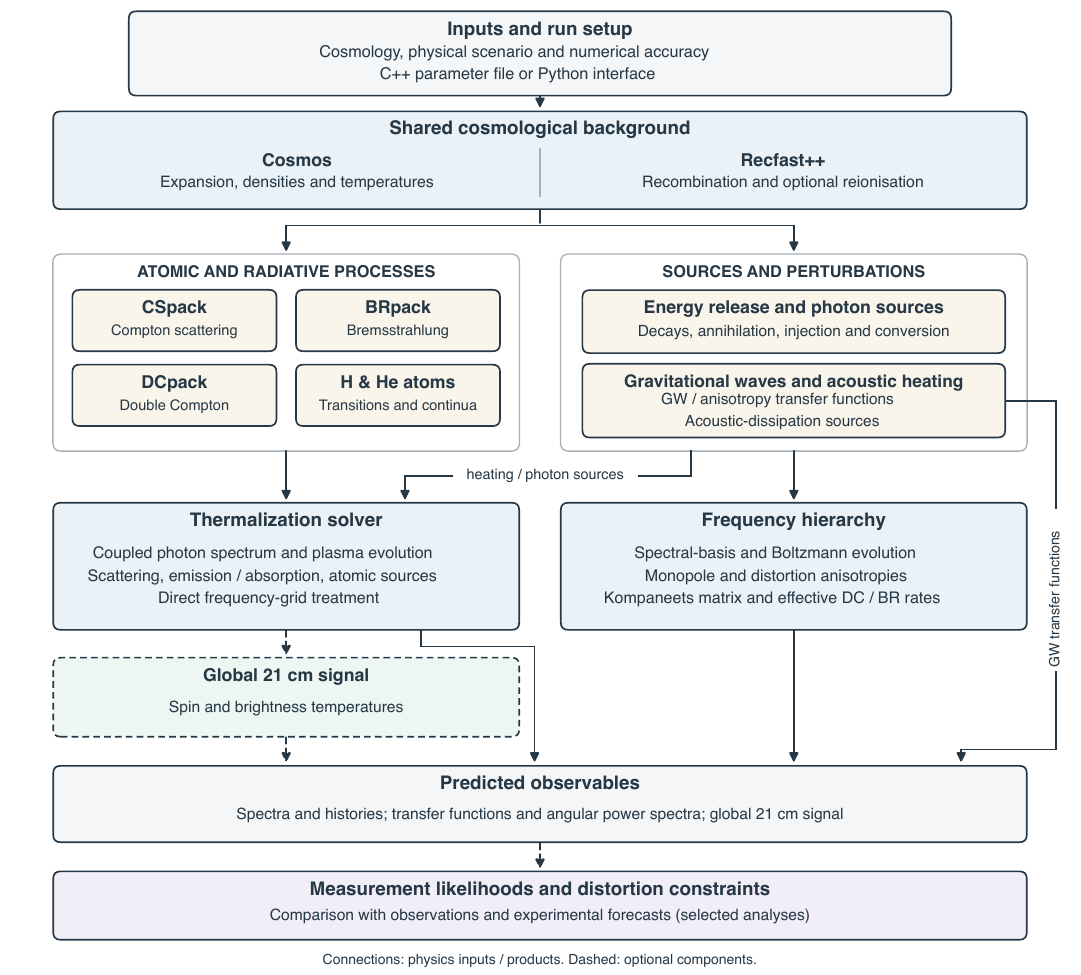}
    \caption{A map of the code, showing how different modules are connected to each other.}
    \label{fig:flowchart}
\end{figure}

The development of \texttt{CosmoTherm} started in 2002 at MPA as part of the PhD research of one of the authors \citep{Chluba2005phd}. However, the general thermalization problem is computationally challenging. Completing the first version of \texttt{CosmoTherm} in 2011 \citep{Chluba2011therm} became possible only after the solvers needed for the cosmological recombination problem became available in \texttt{CosmoRec} \citep{Chluba2010d}.
The original core of the code was able to solve the thermalization problem, evolving the photon spectrum and electron temperature, including thermalization processes and several {\it default} runmodes (i.e., quasi-instantaneous energy release, particle annihilation, decaying particles, dissipation of acoustic waves and adiabatic cooling). The custom solvers were developed by JC, with contributions from Geoff Vasil at CITA  \citep[see][for details]{Chluba2010d}, using a variable timestep and variable order\footnote{It can be shown that the maximal stiffly stable order is six, which was indeed implemented for {\tt CosmoTherm}. However, usually a fourth-order scheme is applied.} implicit Gear's method \citep{Gear1971}. The second-order parabolic partial differential equation is discretized using variable-order Lagrange interpolation (usually with a 5-point stencil). The coupled electron temperature equation and energy exchange integrals are then added to form a stiff integro-differential equation problem with algebraic constraints. The implicit scheme allows evolving this system using both numerical and analytical Jacobian matrix setups and sparse matrix solves. 

The code also adopts the GNU Scientific Library (GSL) for numerical integration, spline interpolation and the evaluation of special functions \parencite{GSL}. 
The {\tt Boost} library is used as part of the FH implementation. 
For real-time illustration and debugging, the {\tt Grace} library can be activated to provide movies of the evolving average distortions.
Originally, the standard recombination history was provided by \texttt{CosmoRec} \parencite{Chluba2010c,Chluba2010d} and was assumed to be unaffected by energy injection. The current version uses \texttt{Recfast++}, a rewritten and extended C++ version of \texttt{Recfast} \citep{SeagerRecfast1999} that incorporates recombination corrections derived from \texttt{CosmoRec}, to compute the background recombination history \parencite{Chluba2010c,Chluba2010d, Shaw2011}. This approach is justified in regimes when non-standard cosmologies are considered. The ionisation fractions can also be evolved together with the photon spectrum and electron temperature. The code was subsequently extended with a module for computing standard CMB temperature anisotropies, whose results have been tested against \texttt{CAMB} \citep{CAMB} and \texttt{CLASS} \citep{CLASSCODE}.


Many different developers have contributed to \texttt{CosmoTherm} through the years, expanding its functionalities and source terms. A complete list can be found in the {\tt CosmoTherm} online documentation. Here we provide an overview of the main software packages currently available with main code developers. Figure \ref{fig:flowchart} illustrates how these are connected. 
\begin{itemize}

    \item \textbf{Cosmological background and {\tt CosmoRec/Recfast++}:}
    JC and Luke Hart.

    \item \textbf{Hydrogen \& Helium atomic libraries:}
    JC, Rajat Thomas, Luke Hart \citep{Chluba2007, Chluba2010c, Hart2020Hubble}.

    \item \textbf{Bremsstrahlung routines {\tt BRpack}:}
    JC, Boris Bolliet and Andrea Ravenni \citep{Chluba2020BRpack}.

    \item \textbf{Double Compton routines {\tt DCpack}:}
    Andrea Ravenni and JC  \citep{Ravenni2020DC}.

    \item \textbf{Detailed Compton-scattering package {\tt CSpack}:}
    Abir Sarkar and JC \citep{CSpack2019}, which was also used for investigations of large distortion scenarios \parencite{Chluba2020large, Acharya2022large}. 

    \item \textbf{Gravitational-wave and acoustic heating module:}
    Tom Kite \citep{Kite2021GW, Kite2022GWtransfer}.
    
    \item \textbf{Global 21-cm and custom reionisation modelling:\footnote{The first implementation of this module was indeed delivered by Jiten Dhandha as part of their summer project in Manchester and then first applied in the paper quoted. The Python interface was also started during this period.}}
    Jiten Dhandha, Sandeep Kumar Acharya and JC \citep{ADC2022}.

    \item \textbf{Frequency Hierarchy module:}
    Tom Kite, Andrea Ravenni and JC \citep{chluba_spectro-spatial_2023-I, chluba_spectro-spatial_2023-II, kite_spectro-spatial_2023-III}, with subsequent contributions
    from Sara Evangelista \citep{Evangelista2025, Chluba2026a}, Wayne Hu and David Zegeye \citep{Hu2026gauge}.


    \item \textbf{Measurement likelihoods and distortion constraints:}
    Sandeep Kumar Acharya, Bryce Cyr and JC \citep{Acharya2023, Cyr2023}.


\end{itemize}
Some of the aforementioned code modules are also available as standalone routines with examples at \url{https://github.com/CMBSPEC/} or at \url{www.chluba.de/science}.

\subsection*{Available heating and photon-source terms}
We first list some of the default runmodes that were originally implemented in 2011 by JC and used for first distortion forecasts in \citep{Chluba2013fore, Chluba2013PCA}. These include

\begin{itemize}
    \item \textbf{Adiabatic cooling and associated
    photon--matter energy exchange:} this is one of the standard distortion signals \citep{Chluba2005phd, Chluba2011therm, Khatri2011BE}.

    \item \textbf{Particle-annihilation heating:}  to model both s- and p-wave annihilation inspired by \citep{McDonald2001}. The annihilation efficiency and particle abundance have to be set.
     
    \item \textbf{Particle-decay heating:} particles with a set lifetime, $t_\mathrm{X} \sim 1 / \Gamma_\mathrm{X}$, heat the CMB photons indirectly (direct photon production is neglected). One can also choose the decay efficiency, $f^*_\mathrm{X}$, following the parametrisation of \textcite{Chen2004}.

    \item \textbf{Instantaneous (or gaussian) photon injection:} this source is modelled by a narrow Gaussian with $\sigma_z / z_\mathrm{h} = 0.001$ in redshift or $\sigma_t / t_\mathrm{h} = 0.025$ in time  \citep{Chluba2013}.

    \item \textbf{Acoustic-damping heating:}
    This includes the original thermalization framework \citep{Chluba2012, Chluba2012inflaton}, which was later overhauled for the FH mixing/heating routines.

    \item \textbf{Tabulated heating histories:} the heating history can be defined using an external file. This has to supply the energy-release history, $\frac{1}{\rho_{\gamma}(z)}\frac{\mathrm{d}\mathcal{Q}}{\mathrm{d}z}$, as a function of redshift.

    \item \textbf{Single-photon injection:} defines a single-photon injection source which allows one to compute the photon injection Green's function \citep{Chluba2015GII}.

\end{itemize}
This is complemented by various runmodes for repeated computations such as {\tt Greens}, {\tt Greens-nu} and the {\tt CosmoTherm} batch and loop runmodes for parallel computations. 

In addition to the default functionality summarized above, the former CMBSPEC team in Manchester developed a wide range of modules to allow modelling of
\begin{itemize}

    \item \textbf{Continuous photon injection from decaying particles:} accounts for particles decaying directly into photons, including changes to the ionisation history and possible stimulated decay induced by the CMB radiation field. -- Boris Bolliet and JC~\citep{Bolliet2021}.

    \item \textbf{Soft-photon emission/heating :} accounts for the effect of soft photon absorption by the free-free process on the 21cm signals. -- Sandeep Kumar Acharya, Bryce Cyr and JC \citep{Acharya2023, Cyr2024SPH}.

    \item \textbf{Cosmic-string emission:} accounts for the production of photons by networks of superconducting cosmic strings. -- 
    Bryce Cyr and JC \citep{Cyr2023, Cyr2023CSS}.

    \item \textbf{Photon-dark-photon conversion:} allows computing the distortions created by resonant conversion of photons into dark photons. -- 
    JC and Bryce Cyr for monopole distortions \citep{Chluba2024DP} and 
    subsequent FH extension by Sara Evangelista, Bryce Cyr and JC \citep{Evangelista2026}.

    \item \textbf{Photon-axion conversion:} same as for dark photons but now for axions converting in the presence of magnetic fields. --
   JC and Bryce Cyr \citep{Cyr2024Axions}.

    \item \textbf{General FH source-function framework:} implementation of photon injection sources to the FH module. -- 
    Sara Evangelista and JC.
    
\end{itemize}
All these run modes and modules have many parameters that can be used to illustrate solutions, scan the parameter space and produce figures and databases. In addition to distortion signals, {\tt CosmoTherm} can also compute the standard CMB power spectra including B-mode signals (added by JC recently) together with distortion cross power spectra.

\subsection{User interface and documentation}

The parameters used for a \texttt{CosmoTherm} run are specified in parameter files. A reference file, \texttt{parameters-ref.ini}, is provided as part of the repository, together with example parameter files for specific scenarios. A Python wrapper was originally developed by Jiten Dhandha in 2022 and then expanded by Sara Evangelista in 2026. The original version linked to the core thermalization modules using \texttt{pybind11}. Subsequently, it was integrated with the \texttt{CMake} build system through \texttt{scikit-build-core}, allowing installation as a Python package. In addition, it is now possible to control all the heating scenarios and perform Frequency Hierarchy calculations using Python. Parameters can either be read from the parameter files or set
directly in Python. The interface calls the underlying C++ solvers
and returns the results as Python objects, allowing to be inspected and plotted. Results can
also be saved and reloaded for subsequent analysis. Some example notebooks are provided to explore the existing functionalities. 

Another major improvement with respect to the past is the systematic
documentation of the main files and directories. It is now possible to consult the
documentation for both the C++ and Python parts online, together with
specific guides on using and developing the code. Moreover, example runs for various physical processes have been provided.

\section{Research impact statement}

The \texttt{CosmoTherm} code has played a central role in renewing interest in the field of CMB SDs. The existence of SDs was already theorised by Sunyaev and Zeldovich in the past century \parencite{Sunyaev1969,Sunyaev1970}, but research activity grew substantially following the development of \texttt{CosmoTherm} \parencite{Chluba2011therm}. Even ESA recognised the potential of the field, including the high-precision spectroscopy of the CMB as a possible approach to exploring new physical probes of the early Universe, one of its top three priorities for future large-class missions \parencite{esa2021voyage2050}. The code has enabled precise predictions of the guaranteed distortions within the $\Lambda$CDM cosmological model \parencite{Chluba2016} and has increasingly been employed to obtain influential scientific results \parencite[e.g.,][]{Bolliet2021,Chluba2012inflaton,Acharya2023,Cyr2023}. Although initially distributed through a private repository, the code has been available upon request. Thanks to its comprehensive treatment of the relevant physics and its flexibility, \texttt{CosmoTherm} has become widely used, helping to standardise SD predictions across the field. This role will become increasingly important in preparing for future experiments.

\section{AI usage disclosure}
Generative AI, specifically GPT Sol, has been used to improve the readability of the manuscript and to discuss the content. All the latest developments to make the code more user-friendly, including documentation, extension of the Python interface and the {\tt CMake} build, have been developed using various Claude and ChatGPT models under strict human supervision, with all AI-assisted material reviewed by the authors. In most of the modules added in the last few years, generative AI has been used for discussion, implementation assistance and debugging, with the authors always carefully checking the validity of the resulting implementations.

\section{Acknowledgements}
\placeholder{The development of {\tt CosmoTherm} was strongly supported 
by the ERC under the European Union's Horizon~2020 research and innovation program (grant agreement No 725456; CMBSPEC), which supported the CMBSPEC team at the University of Manchester in 2017-2023. SE is grateful for the Dean’s Doctoral Scholarship awarded by the University of Manchester to fund her PhD and to the Erasmus+ Mobility Programme that allowed her to work in Manchester during her MSc. This work was also supported in part by a grant of access to OpenAI models through the ChatGPT for Academic Researchers program.}

\small

\printbibliography

\end{document}